\documentclass[aps,prl,reprint,groupedaddress,preprintnumbers,floatfix,amsmath,amssymb]{revtex4-2}
\usepackage{graphicx}

\begin{document}

\preprint{NITEP 289}
\title{Inflation and the Scalar Amplitude in Asymptotically Safe Gravity}

\author{Nobuyoshi Ohta}
\email{ohtan.gm@gmail.com}
\affiliation{Nambu Yoichiro Institute of Theoretical and Experimental Physics (NITEP), Osaka Metropolitan University, Osaka 558-8585, Japan}
\affiliation{Department of Physics and Astronomy, Kwansei Gakuin University, Sanda, Hyogo 669-1330, Japan}

\begin{abstract}
Can the running of the Einstein--Hilbert couplings generate both an inflationary plateau and the observed amplitude $A_s$ of primordial curvature perturbations? We integrate the coupled gravitational renormalization-group (RG) flow with and without matter and implement the curvature scale prescription $k^2=\xi R$ at the action level, where $k$ is the RG cutoff, $R$ the Ricci scalar, and $\xi>0$ a dimensionless parameter. The resulting scalaron drives inflation through the end of accelerated expansion. At 60 Einstein-frame e-folds, the pure-gravity trajectory gives a viable scalar spectral index and tensor fraction for some $\xi$, but among the values tested in $0.1\leq\xi\leq15.3$, its smallest formal scalar power is $A_s\simeq18$. Standard Model matter reverses the sign of the infrared slope of the dimensionless cosmological coupling. This sign reversal generates a positive contribution to the induced $R^2$ coefficient proportional to $\xi^2$ and suppresses the scalar power accordingly. In the large-$\xi$ matter regime, the scalar spectral index $n_s\simeq0.9673$ and tensor-to-scalar ratio $r\simeq0.00307$ are insensitive to moderate variations in $\xi$ at fixed e-fold number. The scalar amplitude falls approximately as $\xi^{-2}$, requiring $\xi\simeq1.16\times10^5$ to match the observed $A_s$ with Standard Model field content. Adding three right-handed neutrinos lowers the fitted $\xi$ by about $5\%$, and a further real scalar singlet shifts it by less than one percent. The normalization probes the low-scale part of the dimensionless flow and depends on the curvature scale prescription.
\end{abstract}
\maketitle

\begin{figure*}[t]
\centering
\includegraphics[width=\textwidth]{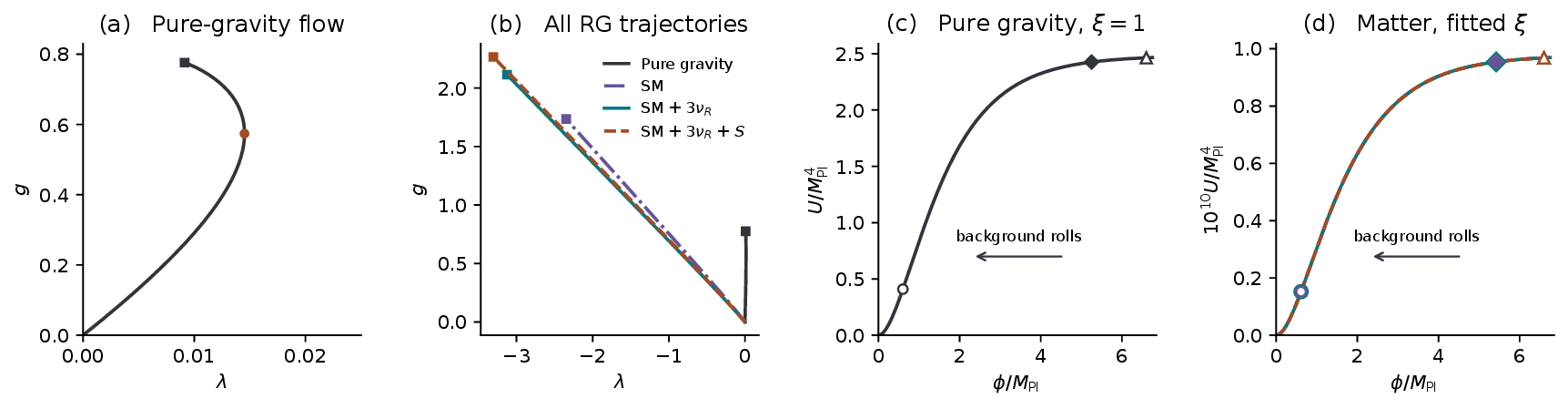}
\caption{(a) Pure-gravity trajectory on the scale $0\leq\lambda\leq0.025$. The filled circle marks the maximum of $\lambda$. (b) All full-II RG trajectories on a common scale. Increasing $k$ takes each trajectory from the origin toward the ultraviolet fixed point (square). (c), (d) Einstein-frame potentials computed from these trajectories for pure gravity at $\xi=1$ and for matter at the values of $\xi$ fitted to $A_s$, respectively. The fitted matter curves nearly coincide. Triangles indicate the chosen initial point on the inflationary attractor, diamonds indicate reference-mode Hubble exit at $N_{E,\mathrm{exit}}=60$, and circles indicate the end of Einstein-frame acceleration at $\epsilon_1=1$. Panels (c) and (d) use different vertical scales.}
\label{fig:rg-potential}
\end{figure*}

\begin{figure*}[t]
\centering
\includegraphics[width=0.92\textwidth]{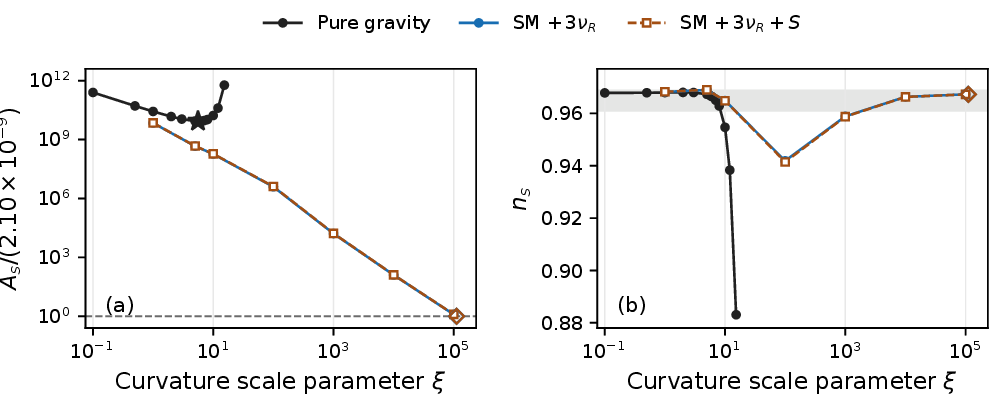}
\caption{Numerical RG results for Hubble exit 60 Einstein-frame e-folds before the end of inflation ($N_{E,\mathrm{exit}}=60$) for pure gravity and the two extensions of the Standard Model. Markers are tabulated numerical values and connecting lines guide the eye. (a) The scalar power $A_s$, divided by the Planck normalization $2.10\times10^{-9}$. Values with $A_s>1$ are formal estimates. The black star marks the smallest pure-gravity $A_s$ among the values of $\xi$ evaluated. The open diamonds in both panels mark the two nearly coincident matter fits. (b) The spectral index $n_s$. Shading shows the Planck $68\%$ interval~\cite{Planck:2018jri}.}
\label{fig:scalar-power-and-tilt}
\end{figure*}

\begin{table*}[t]
\centering
\caption{Numerical results at $N_{E,\mathrm{exit}}=60$. Here $\kappa_{\mathrm{exit}}=G_Nk_{\mathrm{exit}}^2$ with $G_N$ the infrared Newton constant and $k_{\mathrm{exit}}$ the RG cutoff at Hubble exit. SM denotes the Standard Model, $\nu_R$ a right-handed neutrino, and $S$ a real scalar singlet. The final three rows use the measured $A_s$ to fit $\xi$. Large values of $A_s$ are formal evaluations of the leading-order expression.}
\label{tab:results}
\begin{tabular}{lrrrrr}
\hline\hline
Field content & $\xi$ & $\kappa_{\mathrm{exit}}$ & $A_s$ & $n_s$ & $10^3r$\\
\hline
Pure gravity & 1 & 28.46 & 56.75 & 0.96793 & 2.888\\
Pure gravity (lowest $A_s$ found) & 5.58 & 19.54 & 18.10 & 0.96685 & 1.792\\
SM $+3\nu_R$ & 1 & 15.67 & 14.61 & 0.96821 & 4.099\\
SM $+3\nu_R+S$ & 1 & 16.15 & 14.78 & 0.96823 & 4.137\\
SM & $1.1604\times10^5$ & $1.493\times10^{-4}$ & $2.10\times10^{-9}$ & 0.96726 & 3.069\\
SM $+3\nu_R$ & $1.1063\times10^5$ & $1.424\times10^{-4}$ & $2.10\times10^{-9}$ & 0.96727 & 3.070\\
SM $+3\nu_R+S$ & $1.1148\times10^5$ & $1.435\times10^{-4}$ & $2.10\times10^{-9}$ & 0.96726 & 3.069\\
\hline\hline
\end{tabular}
\end{table*}

\textit{Introduction.---}
Inflationary models commonly introduce a scalar field and specify its potential. Starobinsky inflation instead uses a curvature-squared term to give the metric a propagating scalar degree of freedom~\cite{Starobinsky:1980te}. In asymptotically safe gravity~\cite{Reuter:1996cp}, scale-dependent gravitational couplings can generate a nonlinear curvature action even when the action at each RG scale is truncated to Einstein--Hilbert form~\cite{Bonanno:2012jy,Bonanno:2015fga,Bonanno:2018gck}. A nearly scale-invariant spectrum can coexist with a scalar amplitude far above the observed value. Reproducing the observed scalar power $A_s$ at the reference comoving wave number is therefore a separate test of the mechanism.

We use the full nonlinear flow to compare pure gravity with the Standard Model and two extensions under the same curvature scale prescription and infrared boundary condition. The comparison isolates the low-scale running of the cosmological coupling as the origin of a large positive $R^2$ coefficient in the matter models. Evolving the homogeneous solution through the end of acceleration fixes where the reference scale exits the Hubble radius and provides a direct test of the quadratic approximation.

\textit{Flow and effective action.---}
We adopt the four-dimensional type-II flow with self-consistent anomalous dimensions (full II) of Ref.~\cite{Dona:2013qba}. The RG scale $k$ is an infrared momentum cutoff that suppresses fluctuation modes with momenta below $k$ in the effective average action. The running Newton and cosmological couplings are $G(k)$ and $\Lambda(k)$. We define $g=k^2G(k)$, $\lambda=\Lambda(k)/k^2$, and $\kappa=G_Nk^2$, where $G_N=\lim_{k\to0}G(k)$. The RG time is $t=\ln(k\sqrt{G_N})$. Field multiplicities $(N_S,N_D,N_V)$ count real scalars, Dirac-equivalent fermions, and vectors. Besides pure gravity, we consider Standard Model field content $(4,22.5,12)$, the extension $(4,24,12)$ with three singlet right-handed Weyl neutrinos to allow Dirac neutrino masses, and $(5,24,12)$, which adds a real $\mathbb{Z}_2$-odd scalar dark-matter candidate~\cite{Yu:2024singlet}. The Standard Model field count also applies to Majorana neutrino masses generated by the dimension-five Weinberg operator~\cite{Weinberg:1979sa} when the particles responsible for the operator are decoupled at the relevant scales. Our massless truncation includes the fields through their multiplicities and anomalous dimensions and neglects the running and backreaction of the Weinberg operator. The Standard Model fixed point quoted below is that of this field-content truncation. We take vanishing homogeneous matter fields and use the single-field scalaron spectra.

At small $\kappa$ we impose $g=\kappa+O(\kappa^2)$ and $\lambda=c_m \kappa+O(\kappa^2)$, where $c_m=\lim_{\kappa\to0}\lambda(\kappa)/\kappa$ is the infrared slope. This selects a trajectory with zero constant part of $\Lambda(k)$. The flow equations and numerical checks are given in the Supplemental Material~\cite{supplement}. The pure-gravity and Standard Model fixed points reproduce the full-II benchmarks of Ref.~\cite{Dona:2013qba}. In order of increasing matter content, the ultraviolet fixed points $(g_*,\lambda_*)$ are $(0.77611,0.00914)$, $(1.73542,-2.34798)$, $(2.11430,-3.12380)$, and $(2.26612,-3.30346)$. In each case the two critical exponents of this truncation are real and positive. Figure~\ref{fig:rg-potential}(b) shows the integrated trajectories from the Gaussian regime near the origin to their respective ultraviolet fixed points. In pure gravity, $\lambda$ first rises to $0.01452$ at $g\simeq0.574$ and then decreases toward $\lambda_*\simeq0.00914$, as seen in panel (a).

The Hubble rate sets the characteristic inverse time scale of the inflationary background. In the spatially flat Jordan frame, $R=6(2-\epsilon_{H,J})H_J^2$, where $H_J=d\ln a_J/dt_J$ and $\epsilon_{H,J}=-d\ln H_J/d\ln a_J$. In the quasi-de Sitter regime, $|\epsilon_{H,J}|\ll1$, so $R\simeq12H_J^2$. An RG cutoff proportional to $H_J$ in this regime can therefore be represented covariantly by $k^2=\xi R$ with a free dimensionless constant $\xi>0$.

The advantage of the curvature prescription is that $R$ is a local scalar constructed from the Jordan-frame metric. The cutoff can thus be specified directly in the metric action without choosing a cosmological time slicing or introducing an additional background field. We adopt this prescription on the positive-curvature inflationary branch. Substituting it into the action before metric variation yields a diffeomorphism-invariant metric theory whose equations include the curvature dependence of the running couplings,
\begin{align}
 S_J &=\frac{M_{\rm Pl}^2}{2}\int d^4x\sqrt{-g_J}\,\mathcal F(R),\\
 \mathcal F(R)&= R\,\frac{\kappa}{g(\kappa)}[1-2\xi\lambda(\kappa)],
 \qquad \kappa=G_N\xi R ,
 \label{eq:action}
\end{align}
where $R$ is the Ricci scalar of the Jordan-frame metric $g_{J\mu\nu}$, $g_J=\det(g_{J\mu\nu})$, and $M_{\rm Pl}=(8\pi G_N)^{-1/2}$ is the reduced Planck mass. Primes denote derivatives with respect to $R$. For $F=\mathcal F'(R)>0$ and $\mathcal F''(R)>0$, the Einstein-frame metric is $g_{E\mu\nu}=F g_{J\mu\nu}$ and the scalaron is canonical~\cite{DeFelice:2010aj}, with
\begin{equation}
 \phi=\sqrt{\frac32}M_{\rm Pl}\ln F,\quad
 U=\frac{M_{\rm Pl}^2}{2}\frac{RF-\mathcal F}{F^2}.
 \label{eq:U}
\end{equation}
Here $U(\phi)$ is the Einstein-frame potential of the scalaron, the propagating scalar degree of freedom of the RG-improved metric action.

The high-curvature behavior follows from the RG fixed point. If $g\to g_*$ and $\lambda\to\lambda_*$, Eq.~\eqref{eq:action} gives
\begin{equation}
 \mathcal F(R)\longrightarrow
 \frac{G_N\xi}{g_*}(1-2\xi\lambda_*)R^2 .
 \label{eq:fixedpoint-action}
\end{equation}
For pure gravity, $\lambda_*>0$ and the $R^2$ coefficient in Eq.~\eqref{eq:fixedpoint-action} is positive only for $\xi<1/(2\lambda_*)\simeq54.7$, whereas for the matter trajectories considered here, $\lambda_*<0$ and the coefficient remains positive for all $\xi>0$.
This is the scale-invariant curvature dependence on the constant-curvature branch of the truncation. A positive coefficient gives a constant scalaron potential in this limit. Departures from the fixed-point form generate a slope, and the full flow allows us to follow that slope into the exit region. This limit does not locate Hubble exit or determine the measured amplitude.

\textit{Inflationary evolution and power.---}
Let $a_E$ and $t_E$ be the Einstein-frame scale factor and proper time, with $H_E=d\ln a_E/dt_E$. We use $n_E=\ln a_E$, $u=M_{\rm Pl}^{-1}d\phi/dn_E$, and $L=M_{\rm Pl}(dU/d\phi)/U$. For the trajectories in Fig.~\ref{fig:rg-potential}, we initialize the already-accelerating background on the high-curvature side of the potential at $\phi/M_{\rm Pl}=6.6$, with $u=-L$, and integrate
\begin{equation}
 \frac{du}{dn_E}=-\left(3-\frac{u^2}{2}\right)(u+L),\quad
 H_E^2=\frac{U}{M_{\rm Pl}^2(3-u^2/2)}
\end{equation}
until the first Hubble-flow parameter $\epsilon_1=-d\ln H_E/dn_E=u^2/2$ reaches unity. For example, pure gravity at $\xi=1$ reaches this point at $G_NR=0.272$. The Jordan-frame acceleration ends later, at $G_NR=0.1245$. With this choice of initial conditions, the numerical evolution lasts about 190 e-folds for pure gravity and 162 for the fitted matter trajectories. For the reference comoving mode $q_{\mathrm{ref}}=0.05\,\mathrm{Mpc}^{-1}$, the Hubble-exit condition is $q_{\mathrm{ref}}=a_{E,\mathrm{exit}}H_{E,\mathrm{exit}}$. We set $N_{E,\mathrm{exit}}=\ln(a_{E,\mathrm{end}}/a_{E,\mathrm{exit}})=60$. The subscript $\mathrm{exit}$ refers to this crossing, and the benchmark e-fold number depends on the postinflationary expansion. The dimensionless curvature power $A_s$, its spectral index $n_s$, and the ratio $r$ of tensor to scalar power are, at leading order,
\begin{align}
 A_s &=\frac{H_{E,\mathrm{exit}}^2}{8\pi^2M_{\rm Pl}^2\epsilon_{1,\mathrm{exit}}}
 \simeq\frac{U_{\mathrm{exit}}}{24\pi^2M_{\rm Pl}^4\epsilon_{1,\mathrm{exit}}},\label{eq:scalar-amplitude}\\
 n_s&=1-2\epsilon_{1,\mathrm{exit}}-\epsilon_{2,\mathrm{exit}},\quad
 r=16\epsilon_{1,\mathrm{exit}},\qquad
 \epsilon_2=\frac{d\ln\epsilon_1}{dn_E}.
\end{align}

The amplitude $A_s=\mathcal P_{\mathcal R}(q_{\mathrm{ref}})$ is the dimensionless power of the primordial comoving curvature perturbation at the reference wave number. On super-Hubble scales in the single-field attractor, this perturbation measures spatial variations in the integrated expansion from a spatially flat slice to a uniform-density slice. Its characteristic amplitude is the scalaron fluctuation $H_{E,\mathrm{exit}}/(2\pi)$ divided by the magnitude of the background field displacement per e-fold. The Planck normalization $A_s\simeq2.10\times10^{-9}$ corresponds to $\sqrt{A_s}\simeq4.6\times10^{-5}$~\cite{Planck:2018jri}.

Figure~\ref{fig:rg-potential}(c) and (d) show the potentials reconstructed from the full RG trajectories using Eqs.~\eqref{eq:action} and \eqref{eq:U}. For pure gravity at $\xi=1$, the field rolls from $\phi_{\mathrm{exit}}/M_{\rm Pl}\simeq5.25$ to $\phi_{\mathrm{end}}/M_{\rm Pl}\simeq0.604$, corresponding to $\kappa\simeq28.46$ and $0.272$, respectively. For the fitted matter trajectories the corresponding field values are about $5.42$ and $0.615$, with $\kappa\simeq(1.4\text{--}1.5)\times10^{-4}$ and $(1.1\text{--}1.2)\times10^{-6}$. Thus the fitted backgrounds probe the near-Gaussian part of the RG flow. Although the matter and pure-gravity examples have similar $\epsilon_{1,\mathrm{exit}}$, the potential at Hubble exit falls from $U_{\mathrm{exit}}/M_{\rm Pl}^4\simeq2.43$ to $9.54\times10^{-11}$. Equation~\eqref{eq:scalar-amplitude} relates this suppression directly to the change from the formal pure-gravity value $A_s\simeq56.75$ to the observed $A_s\simeq2.10\times10^{-9}$.

The dependence on $\xi$ is summarized in Fig.~\ref{fig:scalar-power-and-tilt} and Table~\ref{tab:results}. In pure gravity, some values of $\xi$ give a scalar spectral index $n_s$ within the Planck interval and a tensor fraction well below the BK18 upper bound $r_{0.05}<0.036$~\cite{Planck:2018jri,BICEP:2021xfz}. Among the pure-gravity values evaluated over $0.1\leq\xi\leq15.3$, the smallest formal power is $18.10$ at $\xi=5.58$, about $8.6\times10^9$ times the measured amplitude. A formal value above unity signals the failure of linear perturbation theory on this background. At $\xi=1$, adding matter reduces the formal power by a factor of about four. At intermediate $\xi$ the matter spectra become redder, reaching $n_s\simeq0.942$ near $\xi=100$ among the points shown. At large $\xi$, $n_s$ increases again while the scalar power falls approximately as $\xi^{-2}$. The fitted large-$\xi$ solutions give $n_s\simeq0.9673$, compatible with the Planck benchmark and below the central value of the ACT DR6 combination with CMB lensing and DESI Y1 BAO, $n_s\simeq0.974\pm0.003$~\cite{ACT:2025DR6}.

\textit{Why matter changes the normalization.---}
Near $\kappa=0$, the full-II flow gives $\kappa/g=1+a_m\kappa+O(\kappa^2)$ and $\lambda=c_m\kappa+O(\kappa^2)$, with
\begin{align}
 a_m &=\frac{46-N_S-2N_D+4N_V}{12\pi},\label{eq:am}\\
 c_m &=\frac{N_S-4N_D+2N_V+2}{16\pi}.\label{eq:cm}
\end{align}
Substituting these expansions into Eq.~\eqref{eq:action} gives
\begin{equation}
 \mathcal F= R+G_N C_2R^2+O(G_N^2 R^3),\qquad
 C_2=a_m\xi-2c_m\xi^2 .
 \label{eq:c2}
\end{equation}
In pure gravity $c_m=1/(8\pi)$, and the condition $C_2>0$ for a positive low-curvature $\mathcal F''$ requires $0<\xi<46/3$. The negative quadratic contribution limits the height suppression attainable by increasing $\xi$ on this branch. For Standard Model field content $c_m=-60/(16\pi)$. The two extensions give $c_m=-66/(16\pi)$ and $-65/(16\pi)$. Thus the Standard Model multiplicities already provide the sign reversal. At large $\xi$, $C_2\simeq2|c_m|\xi^2$ and the quadratic action gives
\begin{equation}
 U_{\rm quad}=\frac{\pi M_{\rm Pl}^4}{C_2}
 \bigl(1-e^{-\sqrt{2/3}\phi/M_{\rm Pl}}\bigr)^2 .
 \label{eq:star}
\end{equation}
\textit{Analytic approximations and their accuracy.---}
For the quadratic action write $y=\exp(\sqrt{2/3}\,\phi/M_{\rm Pl})$. The potential slow-roll parameters are $\epsilon_V=(M_{\rm Pl}^2/2)(U_{,\phi}/U)^2$ and $\eta_V=M_{\rm Pl}^2 U_{,\phi\phi}/U$, where commas denote derivatives with respect to $\phi$. To first slow-roll order, $d\phi/dn_E\simeq-M_{\rm Pl}^2 U_{,\phi}/U$ gives $\epsilon_1\simeq\epsilon_V$ and $\epsilon_2\simeq4\epsilon_V-2\eta_V$. For the fitted Standard Model trajectory, the Hubble-flow values at exit are $\epsilon_{1,\mathrm{exit}}\simeq1.92\times10^{-4}$ and $\epsilon_{2,\mathrm{exit}}\simeq3.24\times10^{-2}$. For the quadratic potential the potential parameters are
\begin{align}
 \epsilon_V &= \frac{4}{3(y-1)^2},\qquad
 \eta_V = \frac{4(2-y)}{3(y-1)^2},\\
 N_E &\simeq \frac34\left[y_{\mathrm{exit}}-y_e-\ln(y_{\mathrm{exit}}/y_e)\right],
 \quad y_e=1+\frac{2}{\sqrt{3}},\\
 A_s &\simeq \frac{(1-y_{\mathrm{exit}}^{-1})^2}{24\pi C_2\epsilon_{V,\mathrm{exit}}}.
 \label{eq:slowroll}
\end{align}
Here $y_e$ estimates the end by $\epsilon_V=1$. Using $n_s\simeq1-6\epsilon_{V,\mathrm{exit}}+2\eta_{V,\mathrm{exit}}$ and $r\simeq16\epsilon_{V,\mathrm{exit}}$, this gives $n_s\simeq0.96783$, $r\simeq0.00296$, and $C_2\simeq3.33\times10^{10}$ when normalized to the measured amplitude. At fixed $N_{E,\mathrm{exit}}$, changing $C_2$ rescales the potential without changing its shape in the quadratic approximation. The slow-roll parameters and hence $n_s$ and $r$ are independent of this rescaling, whereas $A_s\propto C_2^{-1}\propto\xi^{-2}$ in the large-$\xi$ matter regime. Matching $A_s$ therefore requires $\xi\simeq1.1\times10^5$ for the matter contents considered here. The fitted $\xi$ scales approximately as $|c_m|^{-1/2}$. This accounts for the ratio $\sqrt{66/60}$ between the Standard Model and the three-neutrino extension, as well as the smaller shift $\sqrt{66/65}$ upon adding the singlet.

To isolate the error of truncating the action, we also integrate the quadratic background using $\epsilon_1=1$ for the end, as for the full flow. At the fitted $\xi$, the quadratic action gives $n_s\simeq0.96736$, $r\simeq0.003079$, and $A_s\simeq2.094\times10^{-9}$ for the two extensions shown in the Table II of the Supplemental Material~\cite{supplement}. The differences from the full flow are of order $10^{-4}$ in $n_s$ and at most $0.32\%$ in $A_s$ and $r$. The full-flow fit corresponds to $C_2\simeq3.21\times10^{10}$ and $\kappa_{\mathrm{exit}}\simeq1.4\times10^{-4}$. The first omitted curvature term is suppressed relative to $R^2$ by $O(\kappa)$ at large $\xi$. The scale-independent shape of Eq.~\eqref{eq:star} cannot describe the dip in $n_s$ at intermediate $\xi$, where the trajectory samples larger $\kappa$.

For pure gravity a rational interpolation between low and high scales supplies a distinct analytic check:
\begin{equation}
 g_{\rm rat}=\frac{\kappa}{1+\kappa/0.776113},\qquad
 \lambda_{\rm rat}=\frac{0.07\kappa}{1+0.07\kappa/0.00914}.
\end{equation}
Write $a=1/0.776113$, $\lambda_\infty=0.00914$, and $b=0.07/\lambda_\infty$. Inserting the interpolation into Eq.~\eqref{eq:action} gives $\xi G_N\mathcal F_{\rm rat}=A \kappa^2+(1-C)\kappa+C \kappa/(1+b \kappa)$, with $A=a(1-2\xi\lambda_\infty)$ and $C=2\xi\lambda_\infty(1-a/b)$. The analytic Einstein-frame potential can then be written parametrically as
\begin{align}
 F_{\rm rat}&=2A \kappa+1-C+\frac{C}{(1+b \kappa)^2},\\
 \frac{U_{\rm rat}}{M_{\rm Pl}^4}
 &=\frac{4\pi \kappa^2}{\xi F_{\rm rat}^2}
 \left[A-\frac{bC}{(1+b \kappa)^2}\right],
\end{align}
with $\phi/M_{\rm Pl}=\sqrt{3/2}\ln F_{\rm rat}$.
The interpolation captures the limiting Newton coupling and the small magnitude of $\lambda$, with reduced accuracy in the cosmological coupling across the crossover. The direct dependence of $\mathcal F$ on the error in $\lambda$ is weighted by $2\xi$. A small absolute error can therefore have a modest effect on the action at $\xi\simeq1$, although predictions also involve curvature derivatives. At $\xi=1$, the rational approximation gives $n_s=0.96738$, $r=0.003076$, and formal $A_s=53.25$, versus $0.96793$, $0.002888$, and $56.75$ from the full flow. The approximate and numerical trajectories yield the same conclusion about the normalization.

\textit{Scope and implications.---}
Thresholds, matter interactions, an independent curvature-squared coupling, and other improvements of the gravitational truncation can affect the normalization. The dark-matter result concerns the scalar's contribution to the gravitational flow. Its relic abundance depends on portal parameters and postinflationary history. Within the adopted flow and scale prescription, the sign of the infrared cosmological running controls whether the scalaron plateau can reach the observed normalization.

\begin{acknowledgments}
I would like to thank Roberto Percacci for valuable suggestions for using the improved RG equations and for confirming the typographical errors in the published Physical Review D version of Ref.~\cite{Dona:2013qba}, which are corrected in arXiv:1311.2898v4. I would also like to thank Rong-Gen Cai, Chiang-Mei Chen and Yungui Gong for discussions at the early stage of this work.
\end{acknowledgments}

\end{document}


\title{Supplemental Material for Inflation and the Scalar Amplitude in Asymptotically Safe Gravity}
\author{Nobuyoshi Ohta}
\email{ohtan.gm@gmail.com}
\affiliation{Nambu Yoichiro Institute of Theoretical and Experimental Physics (NITEP), Osaka Metropolitan University, Osaka 558-8585, Japan}
\affiliation{Department of Physics and Astronomy, Kwansei Gakuin University, Sanda, Hyogo 669-1330, Japan}

\maketitle
\section{Unified full-II flow for gravity with and without matter}
\label{app:full_ii}

We collect the four-dimensional type-II equations of
Ref.~\cite{Dona:2013qba}, arXiv:1311.2898v4, including the corrected
ghost coefficients. Here $k$ is the infrared RG momentum cutoff, $G(k)$ and $\Lambda(k)$ are the running Newton and cosmological couplings, and $G_N=G(0)$ is the infrared Newton constant. Let $t=\ln(k\sqrt{G_N})$,
$g=k^2G(k)$, $\lambda=\Lambda(k)/k^2$, and $z=1-2\lambda$.
The anomalous dimensions $\eta_h$, $\eta_c$, $\eta_S$, $\eta_D$, and $\eta_V$ refer to the graviton, ghost, scalar, fermion, and vector fields, respectively. Write $\beta_g=dg/dt$ and $\beta_\lambda=d\lambda/dt$. The
multiplicities $N_S$, $N_D$, and $N_V$ count real scalars, Dirac
equivalents, and vectors, respectively. Equations (21) and (22) of
Ref.~\cite{Dona:2013qba} reduce to

\begin{align}
 \beta_g &= 2g-g^2Q,\qquad
 \beta_\lambda=-2\lambda+g(P-\lambda Q),
 \label{eq:matter_beta}\\
 12\pi Q &= \frac{13(4-\eta_h)}{z}+10(4-\eta_c)
 -\frac{N_S}{2}(4-\eta_S)-N_D(4-\eta_D)+N_V(8-\eta_V),\\
 12\pi P &= \frac{5(6-\eta_h)}{z}-4(6-\eta_c)
 +\frac{N_S}{2}(6-\eta_S)-2N_D(6-\eta_D)+N_V(6-2\eta_V).
\end{align}

The equations for the graviton and Faddeev--Popov ghost anomalous
dimensions, Eqs.~(23)--(31) of Ref.~\cite{Dona:2013qba}, are
\begin{align}
 \eta_h &=g\left[
 a(\lambda)+c(\lambda)\eta_h+e(\lambda)\eta_c
 -\frac{N_S}{120\pi}(2-\eta_S)
 +\frac{3N_D}{200\pi}(5+\eta_D)
 +\frac{3N_V}{80\pi}(8+\eta_V)\right],\\
 \eta_c &=g\left[b(\lambda)+d(\lambda)\eta_h
                      +f(\lambda)\eta_c\right],
 \label{eq:rg_ghost}
\end{align}
with
\begin{align}
a(\lambda) &= \frac{a_0 + a_1 \lambda + a_2 \lambda^2 + a_3 \lambda^3 + a_4 \lambda^4}{30720 \pi^2 (1-2\lambda)^4},~~
c(\lambda) = \frac{16\lambda-23}{160\pi(1-2\lambda)^3}, ~~
e(\lambda)=-\frac{5}{24\pi}, \notag\\
b(\lambda) &=\frac{13\lambda-19}{6\pi(1-2\lambda)^2}, ~~
d(\lambda)=\frac{25}{96\pi(1-2\lambda)^2}, ~~
f(\lambda) =\frac{13}{96\pi(1-2\lambda)},
\end{align}
with
\begin{align}
a_0 = 32000\pi, \quad
a_1 =-108544\pi, \quad
a_2=196608 \pi, \quad
a_3=-65536\pi, \quad
a_4= 32768\pi.
\end{align}
The scalar, fermion, and vector anomalous dimensions are obtained
from Eqs.~(32)--(34) of Ref.~\cite{Dona:2013qba} at $d=4$:
\begin{align}
 \eta_S &=-\frac{2g}{3\pi}\left[
 \frac{1-\eta_h/8}{z^2}+\frac{1-\eta_S/8}{z}\right],\\
 \eta_D &= \frac{2g}{\pi}\left[
 \frac{33}{80z^2}\left(1-\frac{\eta_h}{7}\right)
 +\frac{9}{80z}\left(1-\frac{\eta_D}{6}\right)
 -\frac{3}{2z^2}\left(1-\frac{\eta_h}{6}\right)\right],\\
 \eta_V &=-\frac{2g}{\pi}\left[
 -\frac{9}{8z^2}\left(1-\frac{\eta_h}{6}\right)
 +\frac{3}{4z}\left(1-\frac{\eta_V}{8}\right)
 +\frac{3}{4z^2}\left(1-\frac{\eta_h}{8}\right)\right].
 \label{eq:rg_matter_eta}
\end{align}

At each $(g,\lambda)$ we solve this linear system for the five
anomalous dimensions and substitute the solution into $P$ and $Q$.
For the 1L-II check we evaluate the right-hand sides of the
anomalous-dimension equations with the anomalous dimensions set to
zero, and then insert the resulting one-loop values in $P$ and $Q$.
Setting $N_S=N_D=N_V=0$ eliminates all matter contributions.
The graviton--ghost subsystem then determines the pure-gravity
flow, independent of the matter anomalous dimensions.
The matter results use the multiplicities of Table~\ref{tab:matter_fp}.
The critical exponents are the negatives of the eigenvalues of
$\partial(\beta_g,\beta_\lambda)/\partial(g,\lambda)$ at the fixed point.

\section{Boundary conditions and numerical checks}
We use $\kappa=G_Nk^2$ as in the Letter. For the matter trajectories, the integrations start at $\kappa=10^{-16}$ with the leading Gaussian terms $g=\kappa$ and $\lambda=c_m \kappa$, where $c_m=(N_S-4N_D+2N_V+2)/(16\pi)$. We integrate to $\kappa=10^{12}$ to check convergence to the interacting fixed points. For the pure-gravity trajectory we use the same infrared normalization and RG equations with the matter multiplicities set to zero.
Here $\mathcal F(R)$ is the curvature function in the Jordan-frame metric action of the Letter, and primes denote Ricci-scalar derivatives. The inflationary background is initialized in the high-curvature slow-roll regime and evolved on the branch with positive $\mathcal F'$ and $\mathcal F''$. We locate the end of Einstein-frame acceleration at $\epsilon_1=1$, where $\epsilon_1=-d\ln H_E/d\ln a_E$ and $H_E,a_E$ are the Einstein-frame expansion rate and scale factor, respectively. We evaluate the leading Hubble-flow expressions 60 e-folds before that point. The quadratic-action comparison uses the same fitted $\xi$ and the same background and spectrum prescriptions as the full-flow calculation.
\begin{table}[htbp]
\centering
\caption{Non-Gaussian fixed points of the full-II flow. The pure-gravity
and Standard Model rows reproduce the full-II columns of Tables I and III
of Ref.~\cite{Dona:2013qba}, respectively. The axion row is included as a
field-counting check against the corresponding 1L-II entry of Table IV.}
\label{tab:matter_fp}
\begin{tabular}{lrrrrr}
\hline
Matter content & $(N_S,N_D,N_V)$ & $g_*$ & $\lambda_*$ & $\theta_1$ & $\theta_2$ \\
\hline
Pure gravity & $(0,0,0)$ & 0.77611 & 0.00914 & 3.3176 & 1.9251 \\
SM & $(4,22.5,12)$ & 1.73542 & $-2.34798$ & 3.9221 & 1.6512 \\
SM $+\,3\nu_R$ & $(4,24,12)$ & 2.11430 & $-3.12380$ & 3.9297 & 1.6549 \\
SM $+\,3\nu_R$ + scalar DM & $(5,24,12)$ & 2.26612 & $-3.30346$ & 3.9270 & 1.6459 \\
SM $+\,3\nu_R$ + scalar DM + axion & $(6,24,12)$ & 2.44285 & $-3.51294$ & 3.9239 & 1.6363 \\
\hline
\end{tabular}
\end{table}

Table~\ref{tab:matter_fp} reports the fixed points. To check the extended
models against Table IV of Ref.~\cite{Dona:2013qba}, we also used the
1L-II prescription, which evaluates the anomalous dimensions without
their feedback on the right-hand sides of the anomalous-dimension
equations. This gives $(g_*,\lambda_*)=(2.1524,-3.1976)$ for
SM $+\,3\nu_R$ and $(2.4989,-3.6154)$ upon adding the two real
scalars counted as dark matter and an axion, reproducing the values
$(2.15,-3.20)$ and $(2.50,-3.62)$ in Table IV. The full-II entries for
these field contents are given above. The three right-handed neutrinos
and a single real dark-matter scalar correspond to the separate
$(5,24,12)$ row.

\begin{table}[htbp]
 \centering
 \caption{Accuracy of the quadratic action for the two extensions of the Standard Model
 at $N_{E,\mathrm{exit}}=60$. The quadratic-action rows integrate the background
 equations and use the same $\xi$ as the numerical RG fit for
 each matter content.}
 \label{tab:matter_quad}
 \begin{tabular}{llrrr}
 \hline
 Matter content & Action & $n_s$ & $10^3r$ & $10^9 A_s$\\
 \hline
 SM $+\,3\nu_R$ & Full RG & 0.96727 & 3.070 & 2.1000 \\
SM $+\,3\nu_R$ & Quadratic & 0.96736 & 3.079 & 2.0936 \\
SM $+\,3\nu_R$ + scalar DM & Full RG & 0.96726 & 3.069 & 2.1000 \\
SM $+\,3\nu_R$ + scalar DM & Quadratic & 0.96736 & 3.079 & 2.0935 \\
 \hline
 \end{tabular}
\end{table}